\documentclass[onecolumn,notitlepage,letterpaper,superscriptaddress,nofootinbib,longbibliography,prd]{revtex4-2}

\usepackage[english]{babel}
\usepackage[T1]{fontenc}
\usepackage[utf8]{inputenc}

\usepackage{amsmath,amssymb,amsfonts,accents}
\usepackage{graphicx}
\usepackage{float}
\usepackage{comment}
\usepackage{mathrsfs}
\usepackage[normalem]{ulem}
\usepackage{bm}
\usepackage{spalign}

\usepackage{caption}
\usepackage[dvipsnames]{xcolor}
\usepackage[
  pdftoolbar=true,
  pdfstartview=FitH,
  pdfmenubar=true
]{hyperref}
\usepackage{xurl}

\hypersetup{
  colorlinks=true,
  linkcolor=blue,
  filecolor=magenta,
  citecolor=blue,
  urlcolor=blue
}

\usepackage{orcidlink}

\begin{document}

\title{Correspondence between conformal frames and Lorentz boosts}

\author{Sotirios Karamitsos\orcidlink{0000-0002-1773-249X}}
\email{sotirios.karamitsos@ut.ee}
\affiliation{Institute of Physics, University of Tartu, W.\ Ostwaldi 1, 50411 Tartu, Estonia}

\date{\today}

\begin{abstract}
We develop a correspondence between conformal frames in scalar-tensor gravity and relativistic reference frames. We describe frame transformations as acting on the space of scalar-tensor actions, admitting equivalence classes of classically indistinguishable representations of the same theory. By establishing the existence of an isomorphism between the group of Weyl rescalings and the collinear boost group, we demonstrate that the conformal factor between two frames can be mapped to the relative rapidity between two observers. Assigning vanishing rapidity to a sector with minimal coupling identifies the Einstein and Jordan frames as the rest frames of the scalar sector and the matter sector, respectively. We provide a dictionary between Weyl transformations and Lorentz boosts, further underscoring frame invariance and the indifference of physics to frame transformations. 
\end{abstract}

\maketitle
 
\section{Introduction}

Conformal frames are a much discussed topic in general relativity, modified gravity, and particle cosmology. They arise naturally in scalar-tensor models by distributing the scalar coupling in different ways between the scalar and matter sectors: in the Jordan frame, the coupling to matter is minimal, whereas in the Einstein frame, the coupling to curvature is minimal instead. The two frames have advantages in different contexts: for example, the Einstein frame is more convenient for calculating inflationary dynamics and primordial perturbation spectra, whereas the Jordan frame simplifies the description of free-falling test masses. 

The seemingly different physical interpretations of the different frames have led to the so-called ``frame problem'', which asks the question of whether different conformal frames are physically equivalent and whether any particular frame is physically preferred \cite{Faraoni:1998qx, Flanagan:2004bz, Chiba:2013mha,Steinwachs:2013tr,Domenech:2015qoa}.
Despite disagreement on the effect of frame transformations at the quantum level (with both arguments that they are physically meaningful \cite{Herrero-Valea:2016jzz,Banerjee:2016lco} or not physically meaningful \cite{Kamenshchik:2014waa,Pandey:2016unk,Finn:2019aip}),
it is widely agreed that, at the classical level at least, the Jordan frame and the Einstein frame are merely different representations of the same underlying theory. These representations are linked via a frame transformation which, as argued by Dicke~\cite{Dicke:1961gz}, is equivalent to a coordinate-dependent transformation of units. As a result, such transformations must leave the laws of physics invariant, as all unit transformations do.

Inflationary observables were shown to be independent of frame in \cite{Kaiser:1995nv, Catena:2006bd}, and an invariant form of the metric coupling to matter was proposed in \cite{Flanagan:2004bz}. This invariant construction was extended to the rest of the cosmological invariants in \cite{Jarv:2014hma}, which were 
used in \cite{Jarv:2016sow,Kuusk:2016rso} to classify single-field inflationary models into classes yielding identical inflationary predictions. These frame invariants were promoted to frame covariant quantities in \cite{Karamitsos:2017elm}, allowing for an explicitly frame covariant formulation of quantum gravitational theories \cite{Finn:2019aip} and fermionic QFTs \cite{Finn:2020nvn}, which was also extended to minimal supergeometric quantum field theories \cite{Gattus:2023gep}. These results extend to quantum corrections as well, since the Vilkovisky-De Witt formalism applied to these frame covariant formulations of theories produces a frame-invariant effective action. 

The machinery of dimensional analysis can provide a good amount of intuition when interpreting frame transformations. As noted in \cite{Postma:2014vaa}, experiments cannot measure dimensionful quantities: only dimensionless ratios are accessible to measurement. This is reflected in the Buckingham pi theorem, according to which every meaningful, dimensionally consistent physical relation can be expressed in terms of dimensionally invariant quantities. This theorem  is a formalization of the rather intuitive fact that nature is indifferent to our choice of units (since only dimensionless quantities remain invariant under unit transformations), which may, in a sense, be called ``unit covariance''.

Therefore, frame covariance can be understood as a local, differential extension of the unit covariance that underpins the Buckingham pi theorem \cite{Catena:2006gk, Faraoni:2006fx}. Dimensional analysis can also be interpreted as a gauge theory~\cite{Muntz:2026jme}. In this sense, frame covariance shares a core idea with general covariance\footnote{Excluding the principle of equivalence which is a physical rather than a structural statement.}: physical predictions are independent of our conventions. The choice of units and the choice of frame are such conventions. Indeed, frame transformations belong to the vastly larger class of reparametrizations, which can never affect the physics, only our representation of it. Even if specifying a theory in practice requires the choice of a frame or gauge, said theory is guaranteed to make the same predictions even if we change conventions, provided we take care to transform all quantities appropriately to the new frame/gauge.

The analogy between frames and gauges is not only conceptual. Lorentz transformations admit an orbit decomposition of the space of inertial frames, partitioning it in equivalence classes \cite{Marmo:2006rqj}. Similarly, frame transformations partition the model space into orbits of actions related by frame transformations \cite{Kozak:2018vlp, Karamitsos:2025ugq}. As a result, it is natural to wonder how far the analogy can be taken. Intuitively, the rest frame of a test mass and the Einstein frame of a scalar-tensor theory share similarities: they are both the ``simplest'' description of a physical system, and they are both the frames in which ``proper'' quantities are defined (e.g. rest mass/canonical potential). There are more quantities that map straightforwardly between Lorentz frames and conformal frames, and we will demonstrate how this mapping can be made formally as well as understood intuitively. 

The structure of this paper is as follows: in Section~\ref{repst}, we present the mechanism of frame transformations in scalar-tensor theories and the group they admit. In Section~\ref{framinv}, we discuss the equivalence classes induced by the orbits of the frame transformation group and their physical equivalence. In Section~\ref{frameanalogy}, we demonstrate the analogy between the collinear boost group and the Weyl subgroup of the frame group by constructing an isomorphism between the two, and show how this may be used to assign rapidities to the sectors of scalar-tensor theories, making the Jordan and the Einstein frame the two distinguished frames in which one sector is at rest. We conclude in Section~\ref{conclusion}. 

We work in natural units for which $8\pi G = 1$, $\hbar = 1$,  $c = 1$, and with the predominantly plus convention for the metric.

\section{Frames and transformations in scalar-tensor gravity}
\label{repst}

\subsection{Scalar-tensor actions under frame transformations}
A wide class of scalar-tensor theories is captured by the following action:
\begin{align}\label{STaction}
S = \frac{1}{2}\int d^4x \sqrt{-g} \left[ A(\phi) R - B(\phi) (\partial\phi)^2 - 2V(\phi) \right] + S_m [C(\phi) g_{\mu\nu}, \chi],
\end{align}
where the so-called model parameters are $A(\phi)$, the nonminimal coupling, $B(\phi)$, the kinetic prefactor, $V(\phi)$, the scalar potential, and $C(\phi)$, the matter coupling. We assume that $\phi$ runs over the entire real line, and $A>0$ and $C>0$. It is possible to transform between different representations of the theory via a frame transformation, which is a Weyl transformation\footnote{Often confusingly called a conformal transformation in literature. We will use ``Weyl transformation'' throughout the text to refer to the scaling of the metric, and reserve ``conformal factor'' for $\Omega$.} followed by a field reparametrization:
\begin{align}
g_{\mu\nu} &\mapsto \hat g_{\mu\nu} = \Omega^2(\phi) g_{\mu\nu},
\\
\phi &\mapsto \hat \phi = f(\phi). 
\end{align}
After integrating by parts and discarding a boundary term, the theory then transforms to
\begin{align}\label{staction}
\hat S = \frac{1}{2}\int d^4x \sqrt{-  \hat g} \left[ \hat A(  \hat\phi) \hat R -  \hat B( \hat \phi) (\partial \hat \phi)^2 - 2\hat V( \hat \phi) \right] + S_m [ \hat C( \hat \phi) \hat g_{\mu\nu}, \chi],
\end{align}
where
\begin{align}\label{13}
\hat A(\hat\phi) &= \Omega^{-2}A,
\\
\hat B(\hat\phi) &= \frac{1}{\Omega^2 f'^2}
\left[
B + 6A' (\ln \Omega)' - 6A (\ln\Omega)'^2
\right],
\\
\hat V(\hat\phi) &= \Omega^{-4} V,
\\ \label{16}
\hat C(\hat\phi) &= \Omega^{-2}C,
\end{align}
where the right-hand sides are evaluated at $\phi = f^{-1}(\hat \phi)$.
These transformation rules ensure that the class of scalar-tensor theories defined in \eqref{staction} is closed under frame transformations.

The Jordan frame and the Einstein frame are distinguished by featuring a minimal coupling for the matter and the scalar sector, respectively. For the Jordan frame, we have $\Omega_J^2(\phi)=C(\phi)$ and $g^J_{\mu\nu} = C(\phi) g_{\mu\nu}$, making the action
\begin{align}
S_J &= \frac{1}{2}\int d^4x\,\sqrt{-g}
\left[
A_J(\phi)R 
-B_J(\phi)(\partial\phi)^2
-2V_J(\phi)
\right]
+S_m[g_{\mu\nu},\chi],
\end{align}
with
\begin{align}
A_J(\phi) &= C^{-1} A,
\\
B_J(\phi) &= \frac{1}{C}
\left[ B + 3A' (\ln C)' - \frac{3}{2} A (\ln C)'^2 \right],
\\
V_J(\phi) &= C^{-2} V,
\end{align}
where the right-hand sides are now evaluated at $\phi$ after relabelling and we have dropped the indices on the metric quantities. 

For the Einstein frame, we have $\Omega_E^2(\phi)=A(\phi)$ and $g^E_{\mu\nu} = A(\phi) g_{\mu\nu}$, making the action
\begin{align}
S_E &= \frac{1}{2}\int d^4x\,\sqrt{-g }
\left[
R -B_E(\phi)(\partial\phi)^2
-2V_E(\phi)
\right]
+S_m[C_E(\phi) g_{\mu\nu},\chi],
\end{align}
with
\begin{align}
B_E(\phi) &= A^{-1} B + \frac{3}{2} (\ln A)'^2,
\\
V_E(\phi) &= A^{-2} V,
\\
C_E(\phi) &= A^{-1} C.
\end{align}
It is possible to define a canonicalized field in the Jordan frame, leading to a canonical potential as well as a canonical nonminimal coupling. These are given by
\begin{align}
\frac{d\varphi}{d\phi}
&= \sqrt{|B_J(\phi)|},
\qquad
{\bar V}(\varphi) = V_J(\phi(\varphi)),
\qquad
{\bar A}(\varphi) = A_J(\phi(\varphi)),
\end{align}
leading to an action in the ``canonical Jordan frame'':
\begin{align}
S_J &= \frac{1}{2}\int d^4x\,\sqrt{-g}
\left[
{\bar A}(\varphi)R 
- {\rm sgn}(B_J)(\partial\varphi)^2
-2\bar V (\varphi)
\right]
+S_m[g_{\mu\nu},\chi],
\end{align}
which is often chosen as the form to specify an action in the Jordan frame. A negative Jordan-frame kinetic prefactor does not necessarily lead to ghosts because of the scalar–metric mixing.

Similarly, it is possible to canonicalize the field in the Einstein frame\footnote{Sometimes the term ``Einstein frame'' is reserved for the canonicalized action in which both the nonminimal coupling and the kinetic prefactor reduce to unity. We will distinguish between the Einstein frame, which we define by the presence of a minimal coupling, and the canonical Einstein frame, which we define by the presence of both a minimal coupling and a canonical kinetic term}, thus defining the canonical potential and canonical matter coupling:
\begin{align}
\frac{d\varphi}{d\phi}
&= \sqrt{B_E(\phi)},
\qquad
{\bar V}(\varphi) = V_E(\phi(\varphi)),
\qquad
{\bar C}(\varphi) = C_E(\phi(\varphi)),
\end{align}
where $\phi (\varphi)$ here denotes the inverse of $\varphi(\phi)$, the solution to the canonicalizing equation. This leads to the action in the canonical Einstein frame:
\begin{align}
S_E &= \frac{1}{2}\int d^4x\,\sqrt{-g}
\left[
R- (\partial\varphi)^2
-2 {\bar V} (\varphi)
\right]
+S_m[{\bar C}(\varphi)g_{\mu\nu},\chi],
\end{align}
where we assume $B_E(\phi)>0$, which does guarantee that there is no ghost.

\subsection{The frame transformation group}

We can see that frame transformations form a group $\cal F$. The elements $\rho_h$ of this group are parametrized by $h = (\Omega,f)$, where $\Omega$ is a strictly positive smooth function, and $f$ is a diffeomorphism. We can express this group as ${\cal F} = C^{\infty}(\mathbb{R}, \mathbb{R}^+) \rtimes {\rm Diff } (\mathbb{R})$, which is a semidirect product of two groups  \cite{Kozak:2018vlp}. The first is the group of strictly positive smooth functions under pointwise multiplication, and the second is the diffeomorphism group of the real line\footnote{Extended to ${\rm Diff}(\mathbb{R}^N)$ for multiple fields.}, corresponding to Weyl transformations and field reparametrizations, respectively. This is a semidirect product rather than a direct product since reparametrizations change the argument of the conformal factor. 

Then we can define the group action as follows: writing the scalar-tensor action in \eqref{STaction} as $S[g;\phi]$, the group action serves to rewrite the action as
\begin{align}
\rho_{h} S [g;\phi] = S \left[\frac{g}{\Omega[f^{-1}(\phi)]^{2}}; \ f^{-1}(\phi) \right].
\end{align}
This is an exact transformation. If we discard boundary terms, then we can use the transformation rules for the model functions to alternatively describe the group action on the ``model space'' $\mathcal{M}$, which consists of quadruples of the model functions $(A,B,V,C)$. The group action then is
\begin{align}
\rho_{h} \begin{bmatrix}A \\B \\V\\C\end{bmatrix} = 
\begin{bmatrix}
\Omega^{-2}A
\\ 
\Omega^{-2} f'^{-2} [B + 6A' (\ln \Omega)' - 6A (\ln\Omega)'^2]
\\ \Omega^{-4} V
\\ \Omega^{-2} C ,
\end{bmatrix} \circ f^{-1},
\end{align}
where we switch to columns for readability. The composition $f^{-1}$ indicates that the new functions are in terms of the transformed field. 

The group operation, which we denote by $\star$, is explicitly written as 
\begin{align}
(\Omega_2, f_2) \star (\Omega_1, f_1) = \big (\Omega_1 ( \Omega_2 \circ f_1), f_2\circ f_1\big).
\end{align}
As expected, performing a general frame transformation followed by another frame transformation means that the second Weyl rescaling happens before the second reparametrization, which explains why the composition of the Weyl rescaling subgroup only features the first reparametrization function. The identity element and inverse are
\begin{align}
e &= (1, {\rm id}),
\\
(\Omega, f)^{-1} &= \left( \frac{1}{\Omega\circ f^{-1}}, f^{-1} \right),
\end{align}
where 1 by abuse of notation also stands in for the constant unit function. As expected, the group of pure field reparametrizations is isomorphic to ${\rm Diff}(\mathbb{R})$. Then, the Weyl rescaling subgroup $\mathcal{W} = \{ (\Omega, {\rm id} ): \Omega \in C^\infty(\mathbb{R}, \mathbb{R}^+)\}$ is an Abelian normal (closed under conjugation) subgroup of $\mathcal{F}$.

\section{Frame invariance and theoretical equivalence}
\label{framinv}

\subsection{Theoretically equivalent models}

Fundamentally, the goal of theoretical physics is to connect models to predictions, allowing experiment to discriminate between different models. However, many mathematically distinct models can yield identical predictions. If two models express the same underlying physical theory, then they may be called ``theoretically equivalent'', although such a term is difficult to define precisely because there are several criteria for establishing what the physical content of a model is \cite{Weatherall:2018jkq}. However, if we leave aside questions of ontology, i.e. what underlying reality those mathematical structures represent and adopt a positivist/operational view of physics, then we can understand theoretical equivalence in the context of an observational scheme that comprises the quantities to be measured as well as the prescription for extracting predictions from different models. Under such a scheme, two models that predict the same values for observable quantities can be said to be theoretically equivalent in an empirical sense. This equivalence cannot be divorced from the empirical scheme that maps models to their predictions: an alternate scheme applied to the two models may yield different predictions, making them inequivalent. However, when the choice of scheme is unambiguous, we can in turn speak unambiguously about theoretically equivalent or inequivalent theories. 

Note that limits on experimental precision do not affect whether theories are theoretically equivalent in the empirical sense. It is indeed possible to have two inequivalent theories that nonetheless cannot be resolved with the precision available to current experiments. Such theories can be termed ``experimentally indistinguishable''\footnote{As opposed to ``experimentally equivalent'': in this case, the relation is not necessarily transitive, making it a tolerance relation rather than an equivalence relation.} (for some specified precision), but theoretical equivalence under the observational scheme in question requires that the predicted values for the observable quantities are exactly equal, as opposed to within some tolerance of each other. Indeed, within the same observational scheme, if all experimental uncertainties are taken to zero, experimental indistinguishability collapses to theoretical equivalence. 
 
We can formalize the above discussion as follows. Consider a physical system $S$ that can be modeled by a class of models $\cal M$. In order to make connections with observations, we need an observation scheme ${\cal O}= ({\cal Q}, P)$, which consists of the space $\cal Q$ of predictions and the prediction function. The space of predictions can vary: for instance, if we are measuring  $N$ distinct observables, then it becomes ${\cal Q} \subseteq  \mathbb{R}^N$, or it can be ${\cal Q} \subseteq  C^{\infty}(\mathbb{R})$ if the prediction is some function (that we try to fit to experiment). What is important is that the prediction function $P: \mathcal{M} \to {\cal Q}$ takes a model $m\in {\cal M}$ and maps it to a point in $\cal Q$ as $P: m \mapsto q$. 

Two models may be said to be theoretically equivalent, in the sense discussed above, if the observational scheme points to the same prediction, i.e. if $P(m_1) = P(m_2)$. It is easy to see that this scheme therefore admits an equivalence relation $m_1 \sim_{\cal O} m_2$ between models. The equivalence classes in turn admitted by this relation form the fibers of the prediction function, which are the collections of models yielding identical predictions. If an observational scheme that separates frame orbits is used, these collections become solution-equivalent group orbits of scalar-tensor theories in \cite{Kozak:2018vlp, Karamitsos:2019vor}.

Different observational schemes may be isomorphic: consider two schemes that feature the same observable space $\cal Q$ but with different prediction functions, ${\cal O}_1 = ({\cal Q}, P_1)$ and  ${\cal O}_2 = ({\cal Q}, P_2)$. Now consider a bijection $h: {\cal M} \to {\cal M}$. If $P_2 \circ h = P_1$, then $m_1 \sim_{{\cal O}_1} m_2$ is equivalent to $h(m_1) \sim_{{\cal O}_2} h(m_2)$. As a result, $h$ induces a bijection between the two collections of fibers: the two schemes are equivalent in the sense that for predictions calculated with a model under one scheme, there exists one model $h(m)$ that yields the same predictions under the other scheme. This is the case, for instance, when comparing metric and Palatini scalar-tensor inflation: if we have a given model $m_1$ (here represented by a scalar-tensor action) that makes some predictions under the metric formulation (observational scheme A), we can reconstruct the model which gives the same predictions in the Palatini formulation (observational scheme B) \cite{Jarv:2020qqm}. In this sense, the metric and Palatini formulations are isomorphic, as they capture the exact same prediction space \cite{Karamitsos:2025ugq}.

We can therefore formally distinguish between ``theory'' and ``model'', which are terms that are often used interchangeably. Under an observational scheme, a theory is a fiber of $P$, forming a quotient set ${\cal M}/\sim_{\cal O}$ that represents the distinct predictions attainable by the different models. The collection of these fibers, which forms the quotient set, may then be called a ``theory space'', containing the equivalence classes of models that could never be distinguished by observation at any precision.

\subsection{Frame orbits and invariant representations}

We can now make the discussion in the previous section more concrete by applying it to frame transformations in the context of inflationary model building. Given a model of inflation specified by $(A,B,V,C)$, the procedure for extracting slow-roll observables, which operationally defines the prediction function $P$, is as follows:
\begin{enumerate}
\item Calculate the approximate values of the slow-roll parameters $\epsilon$ and $\eta$ in terms of $\phi$ 

\item Calculate the observable parameters $A_s(\phi)$, $n_s(\phi)$ and $r(\phi)$ in terms of the slow-roll parameters

\item Invert the function of the number of e-folds $N(\phi)$ (obtained by using the end of inflation value $\epsilon(\phi_{\rm end}) = 1$) in order to find the observables as functions of $N$
\end{enumerate}

An example would be Higgs inflation, specified by $A = 1 + \xi \phi^2, B=1, V = \lambda \phi^4/4$  (for field values well above the electroweak scale), and we neglect matter contributions as we assume that the energy density of matter is diluted by the energy density of the inflaton. The predictions of this model in the large field limit are
\begin{align}
n_s  &\simeq \frac{1+2 \xi  (3 \delta_m -8 +4 N)}{1+6 \delta_m \xi +8 \xi  N},
\\
r &\simeq  \frac{128 \xi  (1+6 \delta_m \xi  )}{(1+6 \delta_m \xi +8 \xi  N )^2},
\end{align}
where $\delta_m = 1$ for the metric formulation and $0$ for the Palatini formulation.
It is further possible to use the observed value for the strength of the spectrum $A_s (N_*) = A_{s*} $ in order to eliminate one free parameter (e.g. for Higgs inflation with $N_* \approx 60$ and the SM quartic coupling, the nonminimal coupling which is the only free parameter is set to $\xi \approx 17000$ in metric and $\xi \approx 10^9$ in Palatini), but this is not necessary to test the theoretical equivalence between models.  

\begin{figure}[t]
    \centering
     \includegraphics[width=0.50\textwidth]{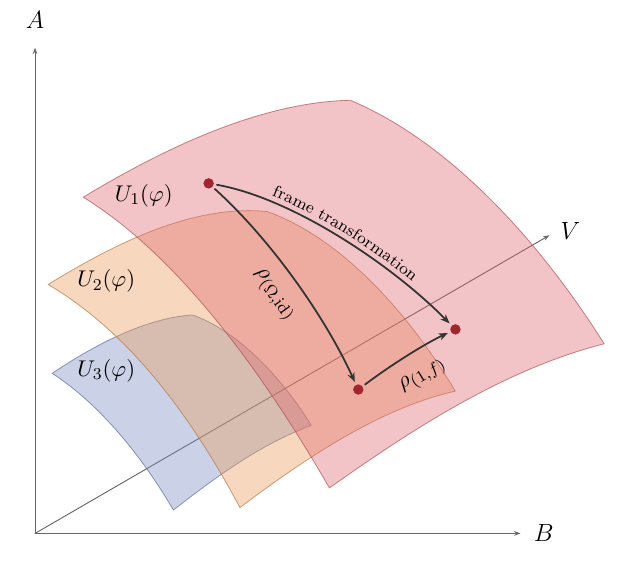} 
\caption{Schematic representation of the model space $\mathcal M$ for single-field scalar-tensor theories with a vanishing matter sector, where each point $m$ corresponds to an action. Each shell represents a frame orbit $\{\rho_h m \mid h\in \mathcal{F}\}$, consisting of different frame representations of the same theory. These sheets, which are the fibers of the quotient projection $t$, are indexed by the canonical potential $U$.}
    \label{fig:modelsframe}
\end{figure}

Extracting slow-roll predictions from any other model $(\hat A,\hat B,\hat V, \hat C)$ related to the above model $(A,B,V,C)$ via a frame transformation yields identical predictions. This occurs even if we do not first transform to the Einstein frame or use an invariant approach, but also if we begin from an arbitrary action in any frame not expressed in terms of invariants, see e.g. \cite{Kaiser:1995nv, Komatsu:1999mt, Hwang:2001pu,Noh:2001ia,Chiba:2008ia,Karciauskas:2022jzd}. This tells us that 
\begin{align}
P (\rho_{h} m)  = P (m)
\end{align}
for the model $m$ in question, meaning the predictions match.
The frame orbit $\{\rho_h m\}$ of this model consists of all models related to $m$ by frame transformation, and the quotient space ${\cal M }/\rho$ is comprised of all the models \emph{up to} their frame representation. This allows us to define the canonical quotient projection
\begin{align}
t: {\cal M} \to {\cal M }/\mathcal{F}.
\end{align}
The fibers of this projection are precisely the frame-transformation orbits whose members lead to the same predictions. In this sense, these orbits are physical theories proper rather than models, because we have modulo'd out their redundant representational degrees of freedom. What this projection does is essentially extract the relevant physics from the model (which for single-field models with a vanishing matter sector is encoded in a single function\footnote{This assumes that the functions do not have any poles. In the presence of poles, a theory is instead specified by multiple canonical potentials, one for each disconnected component of the field-space manifold \cite{Karamitsos:2019vor}}, the canonical potential $U$, leaving the degeneracies due to reparametrization invariance behind). This construction is schematically represented for models with a vanishing matter sector in Fig.~\ref{fig:modelsframe} (adapted from~\cite{Karamitsos:2025ugq}).
 
All this brings us back to the frame-invariant representations of a given model. Suppose we choose a set of frame-invariant quantities, e.g. following \cite{Jarv:2014hma, Jarv:2016sow, Vilson:2015sva}:
\begin{align}
\mathfrak{g}_{\mu\nu} &\equiv A g_{\mu\nu}
\\
\mathfrak{V} &\equiv A^{-2} V,
\\
\mathfrak{C} &\equiv C/A,
\\
\varphi &\equiv \int d\phi \, \sqrt{\frac{B}{A} + \frac{3}{2} \left(\frac{A'}{A}\right)^2   } \, .
\end{align}
These quantities can be used to write the ``Einstein-like'' invariant form of the action as:
\begin{align}
S &= \frac{1}{2}\int d^4 x\,\sqrt{-\mathfrak{g}}\,
\left[
\mathfrak{R}
-\mathfrak{g}^{\mu\nu}\partial_\mu\varphi\,\partial_\nu\varphi
-2\mathfrak{V}(\varphi)
\right]
+S_m \left[\mathfrak{C}(\varphi)\mathfrak{g}_{\mu\nu},\chi\right].
\end{align}
The two invariant model parameters $\mathfrak{V}(\varphi)$ and $\mathfrak{C}(\varphi)$ then become the indices of the fibers of the quotient projection. There are infinite ways to label the fibers (see \cite{Pereira:2026ccq} for a ``Jordan-like'' representation), but as long as the set of frame invariants forms a basis (i.e. they are multiplicatively independent and form a complete set of invariants that separates frame orbits), they fully capture the quotient space and encode a theory independently of its frame representation. 
 
\section{Correspondence with collinear Lorentz boosts}
\label{frameanalogy}

\subsection{Collinear boosts and rapidity}

We can now demonstrate how the two notions of frame (Lorentz and conformal) can map to each other. To begin, we very briefly review the Lorentz group. Flat spacetime is described by the Minkowski metric, given by:
\begin{align}
ds^2 = \eta_{\mu\nu} dx^\mu dx^\nu = -dt^2 + \delta_{ij} dx^i dx^j.
\end{align}
Given a frame $S$ and a Lorentz boost along the $x$-axis to a frame $S'$, we can write:
\begin{align}
x'^{\mu'} &= \Lambda^{\mu'}{}_\mu  x^\mu,
\end{align}
or, in matrix notation, $\bm{x}' = \bm{\Lambda}\bm{x}$, with the preservation of the Minkowski metric $\bf{\Lambda} (\omega)^T \bm{\eta} \bf{\Lambda} (\omega) = \bm{\eta}$ as usual. Written explicitly for one spatial dimension, the transformation is:
\begin{align}
\spalignmat{t'; x'}
&=
\spalignmat{\cosh\omega, -\sinh\omega; -\sinh\omega,\cosh\omega}
\spalignmat{t; x},
\end{align}
where we have parametrized the matrix by the rapidity $\omega \in \mathbb{R}$, which is defined in terms of the velocity as $\omega=\tanh^{-1} v$:
\begin{align}
\bf{\Lambda} (\omega) =
\spalignmat{\cosh\omega, -\sinh\omega; -\sinh\omega, \cosh\omega}.
\end{align}
These boosts form the group of collinear boosts, $SO^+(1,1)$, which is a closed Abelian subgroup of the Lorentz group. The group composition law takes on a simpler form in terms of rapidity:
\begin{align}
\bm{\Lambda} (\omega_1) \bm{\Lambda} (\omega_2)  = \bm{\Lambda} (\omega_1+\omega_2),
\end{align}
and the inverse is given simply by $\bm{\Lambda}^{-1} (\omega) = \bm{\Lambda} (-\omega)$.
  
\subsection{Constructing the group isomorphism}

We are now ready to formally describe the map between the frame transformation group $\mathcal{F}$ and the Lorentz group. In particular, we will show that there is an isomorphism between Weyl transformations and orthochronous collinear Lorentz boosts. 

We first identify each ``pure'' Weyl transformation $(\Omega, {\rm id})$ with its conformal factor $\Omega$, constructing the normal subgroup of the frame transformation group that we identified earlier. With pointwise multiplication, this group is $\mathcal W = \big(C^\infty(\mathbb R,\mathbb R^+),\times\big)$.
The orthochronous collinear boost group is $SO^+(1,1)$. Both these groups have the same cardinality as the continuum, $\mathfrak c=2^{\aleph_0}$, and so a bijection can be constructed between them. We want a bijection that also preserves group composition, so we choose two Hamel bases (one for $C^\infty(\mathbb R,\mathbb R)$ and one for $\mathbb{R}$) over the rationals\footnote{Such bases are guaranteed  to exist as a consequence of the axiom of choice through Zorn's lemma because every linearly independent subset of a vector space over an arbitrary field extends to a basis \cite{Lang2002} (Chapter III, §5, Theorem 5.1, pp. 139–140).}, which allow us to uniquely express the elements of $C^\infty(\mathbb R,\mathbb R)$ and $\mathbb{R}$ as a rational combination of a finite number of basis elements. This means that for a function $g$, we can write
\begin{align}
g = \sum_{k=1}^n q_k f_{\alpha_k},
\end{align}
where $f_{\alpha_k}$ are the finitely many basis functions appearing in the expansion of $g$ and are indexed by $\alpha \in J$ where $|J| = \mathfrak{c}$. Similarly for a number $x$ with a basis $r_{\alpha}$:
\begin{align}
x = \sum_{k=1}^n p_k r_{\alpha_k}.
\end{align}
Both vector spaces have dimension $\mathfrak{c}$ over $\mathbb Q$, so their bases can be indexed by the same $\alpha \in J$.

Once the Hamel bases and their pairing are specified, functions can be paired to numbers through a bijection $\ell$:
\begin{align}
\ell:C^\infty(\mathbb R,\mathbb R)\longrightarrow\mathbb R,
\end{align}
such that the image of a function  is
\begin{align}
\ell(g) = \sum_{k=1}^n q_k r_{\alpha_k}.
\end{align}
As a result, $\ell$ is additive, i.e. $\ell(g+h)=\ell(g)+\ell(h)$. This allows us to assign a boost rapidity to each conformal factor:
\begin{align}
\omega[\Omega] \equiv \ell(\ln\Omega),
\end{align}
where we note that $\omega$ now is a functional.
We may then define the bijection
\begin{align}
\iota:\mathcal W &\longrightarrow SO^+(1,1),
\\
\Omega &\longmapsto
\bm{\Lambda}\big(\omega[\Omega]\big).
\end{align}
Using the additivity of $\ell$ and the rapidity composition law,
we obtain
\begin{align}
\iota(\Omega_1\Omega_2)
&= \bm{\Lambda}\big(\ell(\ln(\Omega_1\Omega_2))\big)
\\
&= \bm{\Lambda}\big(\ell(\ln\Omega_1)+\ell(\ln\Omega_2)\big)
\\
&= \iota(\Omega_1)\,\iota(\Omega_2).
\end{align}
The map also preserves the identity and inverses:
\begin{align}
\iota(1) &= \bm{\Lambda}(0)=\bm{1},
\\
\iota(\Omega^{-1})
&= \bm{\Lambda}\big(-\omega[\Omega]\big)
= \iota(\Omega)^{-1}.
\end{align}
Thus, we have established an isomorphism between the orthochronous collinear boost group and the Weyl rescaling group when viewed as abstract groups (setting aside their topological structure):  
\begin{align}
\mathcal W \cong SO^+(1,1).
\end{align}

\subsection{Minimal coupling and the rest-frame analogy}

The identification of the conformal factor with rapidity is non-canonical, and so there is no preferred numerical rapidity associated with a frame. However, the definitions of the Einstein and Jordan frames supply us with the motivation to associate them to rest frames. Consider a model, and its corresponding action in the so-called ``defining'' frame \cite{Casado-Turrion:2026qvs}, comprised of two sectors:
\begin{align}
S = S_\phi[A g_{\mu\nu};\phi] + S_m [C g_{\mu\nu};\chi]
\end{align}
From this action, 
we can define the following quantities
\begin{align}
\eta_\phi &= \frac{1}{2} \ell (\ln A), 
\\
\eta_m &= \frac{1}{2} \ell (\ln C), 
\end{align}
after the bijection is defined. Thanks to the additivity of $\ell$, both these quantities transform as
\begin{align}
\hat \eta_\phi &=  \eta_\phi - \omega[\Omega],
\\
\hat  \eta_m &= \eta_m - \omega[\Omega],
\end{align}
exactly as the rapidities of two test masses transform under a Lorentz boost. Their relative rapidity is also invariant:
\begin{align}
\eta_\phi - \eta_m = \frac{1}{2} \ell\big(\ln (A/C)).
\end{align}
Crucially, this relative rapidity vanishes \emph{independent} of the bijection $\ell$ when $A = C$.

\begin{figure}[t]
    \centering
     \includegraphics[width=0.90\textwidth]{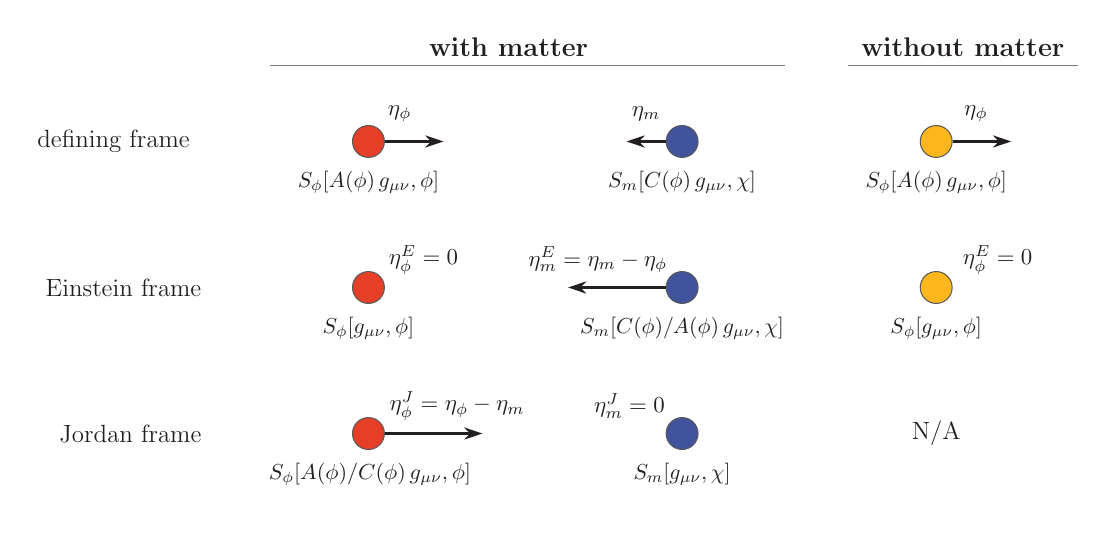} 
\caption{The correspondence between coupling and rapidity in the defining, Einstein, and Jordan frames. The red and blue particles represent the scalar and matter sector, respectively, whereas the yellow particles represent the scalar sector in the absence of matter (where no Jordan frame can be defined). The arrows represent the rapidity of each particle, which is associated with the coupling to gravity of each sector. The Einstein frame brings the scalar sector to rest, whereas the Jordan frame brings the matter sector to rest.}
    \label{fig:rapidities}
\end{figure}

This leads us to the crux of the analogy. The fact that two masses on a line cannot in general be both at rest is dual to the fact that it is not generically possible to have minimal coupling for both sectors of a theory. This extends to  multiple masses with arbitrary velocities and multiple sectors with arbitrary coupling to gravity: generically, only one mass can be at rest and only one sector can be minimally coupled\footnote{Although multiple matter sectors with non-constant relative couplings to gravity are prohibited by the equivalence principle.}. Indeed, the notion of ``minimal coupling'' is analogous to the notion of ``being at rest'': they are both a statement about how a physical system is represented. Therefore, even without an explicit construction of the bijection $\ell$, it is straightforward to assign minimal coupling to zero rapidity\footnote{We can extend this to assign all \emph{constant} couplings to zero rapidity: this requires constructing a bijection between the boost group and the Weyl rescaling group modulo constant rescalings, $\bar {\cal W} = {\cal W}/\mathbb{R}^+$. Since this has the same cardinality as {\cal W}, the same arguments establish $\bar{\mathcal W}\cong SO^+(1,1)$. This also ensures that the relative rapidity between sectors vanishes when $A/C = {\rm const.}$ rather than only when $A = C$.}.

The mapping between coupling and rapidity is shown in Fig.~\ref{fig:rapidities} for a theory with two sectors. We can see that a Weyl transformation shifts both sector rapidities by the same amount, exactly like a Lorentz boost. Therefore, transforming to the Einstein or Jordan frame amounts to choosing which sector is at rest. Furthermore, in the presence of only one sector, there is no relative coupling between sectors: there is only one rest frame, and that is the Einstein frame of the theory, which matches with the intuitive notion that it is not possible to define a Jordan frame in the absence of matter. Much like we do not have access to the ``true'' velocity of the particles (because it does not exist), we similarly do not have access to the coupling of a sector. We can only measure relative velocities and relative couplings. This correspondence between Weyl rescalings and collinear Lorentz boosts is summarized in Table~\ref{tab:conformal_lorentz_analogy}, which presents a dictionary between the two, formalizing the analogy between frame covariance and general covariance discussed in~\cite{Jarv:2026dbb}.

\begin{table}[!t]
\centering
\renewcommand{\arraystretch}{1.3}
\begin{tabular}{ll}
\textbf{Weyl transformations}
& \textbf{Collinear Lorentz boosts} \\
\hline
Weyl transformation $(\Omega,{\rm id})$ & Lorentz boost $\bm{\Lambda}(\omega)$ \\
conformal factor $\Omega$ & boost rapidity $\omega$ \\
composition $\Omega_1\Omega_2$ & rapidity addition $\omega_1+\omega_2$ \\
scalar coupling $A$ & scalar rapidity $\eta_\phi=\omega[\sqrt{A}]$ \\
matter coupling $C$ & matter rapidity $\eta_m=\omega[\sqrt{C}]$ \\
invariant coupling ratio $A/C$ & relative rapidity $\eta_\phi-\eta_m=\omega[\sqrt{A/C}]$ \\
Einstein frame   & scalar sector at rest \\
Jordan frame   & matter sector at rest \\
\end{tabular}
\caption{Dictionary between Weyl transformations and collinear
Lorentz boosts.} 
\label{tab:conformal_lorentz_analogy} 
\end{table}
\section{Conclusion}
\label{conclusion}

A scalar-tensor theory exists independently of the frame used to describe it, exactly like a particle trajectory exists independently of the coordinates used to describe it. Frame transformations and Lorentz boosts do not affect the physics of a system, and therefore can be quotiented out to extract the physical content from its representation. The resulting fibers correspond to \emph{theories} in the sense that their physical content differs, as opposed to \emph{models} which encode the same physics when belonging to the same equivalence class. 

With this distinction in mind, we have formalized the analogy between conformal frames and relativistic reference frames by constructing an isomorphism between Weyl transformations and orthochronous collinear boosts. By identifying minimal coupling with vanishing rapidity, the transformation laws of the couplings correspond to the shifts induced by collinear boosts, allowing us to identify the Einstein and the Jordan frame with the rest frames of the scalar and matter sectors, respectively, regardless of the choice of isomorphism. 

A theory can never be minimal or nonminimal in isolation: we must first specify a frame, just as assigning a speed to a particle requires specifying an observer. One sector can always be made to be minimally coupled in scalar-tensor theories at the price of generically leaving the other sector nonminimally coupled. There are benefits to either choice, but importantly, none of them are preferred or distinguished in terms of making contact with observation. Much like all inertial observers see the same physics, so do all conformal frames, further reinforcing the significance of frame invariance as a direct consequence of the indifference of nature to the way we parametrize it.  

\subsection*{Acknowledgements} 
The author was supported by the Estonian Research Council Mobilitas 3.0 incoming postdoctoral grant MOB3JD1233 ``Inflationary Nonminimal Models: An Investigative Exploration''. The author would like to thank Laur J\"arv for discussion and comments.

\bibliographystyle{utphys_fixed}
\bibliography{refs}

\end{document}